\documentclass[aps,pra,reprint,superscriptaddress,amsmath,amssymb,longbibliography,floatfix,raggedbottom]{revtex4-2}
\usepackage[T1]{fontenc}
\usepackage{graphicx}
\usepackage{capt-of}
\usepackage{booktabs}
\usepackage{bm}
\usepackage{amsthm}
\usepackage{microtype}
\usepackage[colorlinks=true,linkcolor=blue,citecolor=blue,urlcolor=blue]{hyperref}
\graphicspath{{figures/}}
\newcommand{\F}{\mathbb{F}}
\newcommand{\Z}{\mathbb{Z}}
\newcommand{\wt}{\operatorname{wt}}
\newcommand{\rank}{\operatorname{rank}}
\newcommand{\Hom}{\operatorname{Hom}}

\newcommand{\cB}{\mathcal{B}}
\newcommand{\code}[3]{[\![#1,#2,#3]\!]}
\newtheorem{proposition}{Proposition}
\newtheorem{lemma}{Lemma}
\newtheorem{theorem}{Theorem}
\newtheorem{corollary}{Corollary}
\hypersetup{pdftitle={Paired-Frame qLDPC Codes: Short-Logical Obstructions and Torsion-Sensitive Lifts}}

\begin{document}
\title{Removing a Distance Bound of Lifted qLDPC Codes through Homological Torsion}
\author{Yuliang Xiong}
\affiliation{Department of Computer Science, University of Colorado Boulder, Boulder, Colorado 80309, USA}
\author{Yicheng Guang}
\affiliation{Department of Computer Science, University of Colorado Boulder, Boulder, Colorado 80309, USA}
\author{Yueqi Chen}
\affiliation{Department of Computer Science, University of Colorado Boulder, Boulder, Colorado 80309, USA}
\author{Xun Gao}
\affiliation{JILA and Department of Physics, University of Colorado Boulder, Boulder, Colorado 80309, USA}

\date{November 11, 2026}

\begin{abstract}
A lift enlarges a sparse stabilizer code while preserving its local check pattern, but a short logical operator that can be reproduced at every lift degree bounds the distance of the entire lift family.
Existing constructions seldom trace such a bound to a specific short logical operator, or state which permutations of the lift remove it.
We develop paired-frame lifts (PFL), a construction in which the qubits shared by any two check points are grouped in pairs, so that the labels that enforce stabilizer commutation also determine when syndrome contributions cancel.
For PFL77, a mother structure with 77 qubits, we computed 90 exact distances over all frame assignments and all cyclic lifts at degrees three and five, and found that the distance of the mother code alone does not determine the distance of a lift.
We prove that a logical operator of weight 11 survives every cyclic lift whose shifts are reductions of integer-valued labels, which gives $d\leq11$ for this family at every lift degree.
The integral homology of the pairing complex of PFL77 is $\Z^2\oplus\Z_{23}^2$, and its order-23 torsion supplies additional cyclic lifts at degree 23.
One such lift yields a $\code{1771}{759}{d}$ code with check weight 14 and $12\leq d\leq16$.
For this mother structure, the result turns a distance bound into a criterion for excluding lifts.
\end{abstract}
\maketitle

\section{Introduction}
\label{sec:introduction}

Quantum low-density parity-check (qLDPC) codes protect a large quantum system using stabilizer generators of bounded weight and bounded participation per qubit~\cite{mackay2004}.
Constructing such a code requires that the local checks commute and that their joint constraints exclude low-weight logical operators.
Progress on asymptotically good qLDPC codes establishes that sparsity, nonzero rate, and growing relative distance can coexist~\cite{panteleev2021}.
For explicit finite constructions, a remaining task is to understand which structural choices produce protection at the block lengths of interest.

Among these structural choices, a lift is an appealing way to build explicit codes from a small mother structure~\cite{hastings2021,panteleev2021}.
It replaces each node of the mother structure by a set of copies and reconnects the copies through permutations, so that the block length grows while the local incidence pattern and the check weights remain fixed.
However, a larger block length does not imply a larger distance.
If the syndrome cancellations that make up a short logical operator can be reproduced at every lift degree, the weight of that operator bounds the distance of the entire lift family.

Several existing constructions provide explicit templates for lifted codes.
Pair-partition constructions and symplectic halving reach high encoding rates~\cite{lee2026}.
Fiber-bundle codes use a fiber structure to generalize homological products~\cite{hastings2021}, and lifted products over non-Abelian groups yield asymptotically good families~\cite{panteleev2021}.
However, these works bound the distance of a lift family through general parameters, such as the column weight or whether the lift group is Abelian, and they select the permutations by random choice or by screening candidates.
They seldom trace a distance bound to a specific short logical operator of the mother structure, or state which permutations remove it.

In this work, we develop paired-frame lifts (PFL), a construction in which the qubits shared by any two check points are grouped in pairs.
Each incidence between a check point and a qubit carries a local Pauli frame, which fixes the Pauli operators that the checks apply to the qubit, and a permutation, which fixes the copy of the qubit that each copy of the check point acts on.
Requiring the two qubits of every pair to carry the same frame difference and the same permutation difference makes all checks commute.
The same two labels determine when errors go undetected.
The syndrome contributions of two qubits cancel at a check if and only if they agree in Pauli direction and arrive at the same copy of the check.
Following these two conditions around a closed path of check points and qubits relates a short logical operator to the permutations of the lift.

\begin{figure*}[tp]
\includegraphics[width=\textwidth]{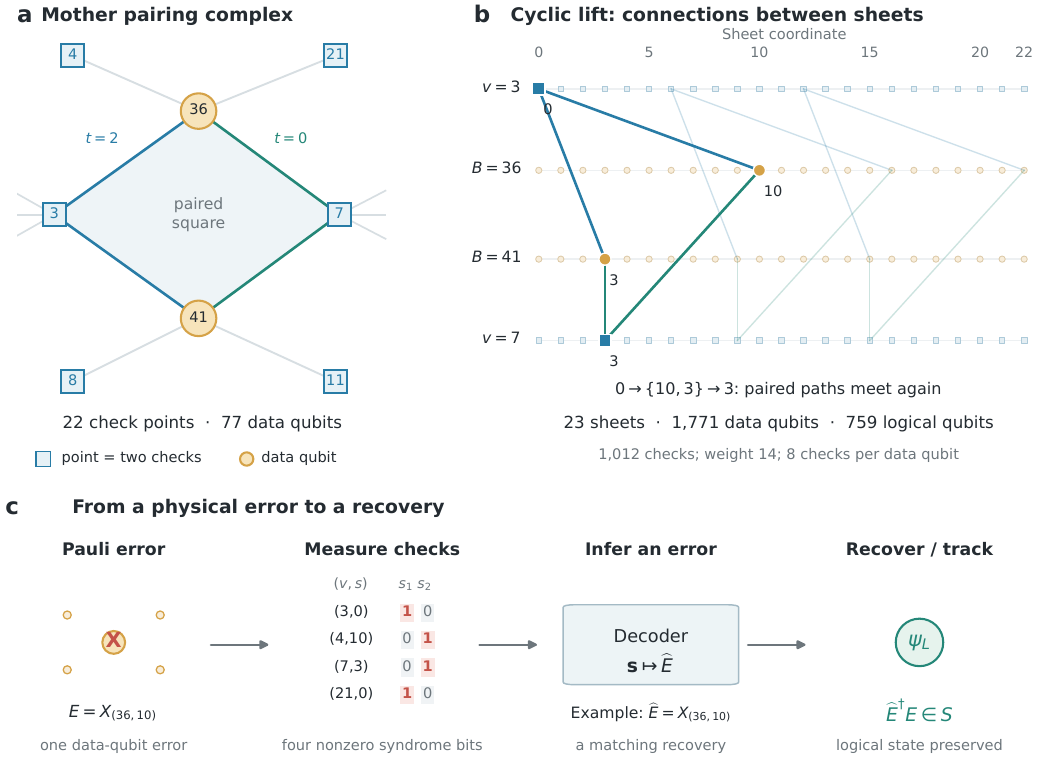}
\caption{PFL connectivity and an error-correction cycle. (a) An actual patch of the PFL77 mother pairing complex: data blocks 36 and 41 share check points 3 and 7, forming a paired square. Their other incidences are shown; each block meets four points, and each point represents two binary checks. Pale stubs indicate omitted neighbours. The displayed frame exponents are 2 on both edges from point 3 and 0 on both edges from point 7. (b) The same square in the degree-23 code studied here. Each horizontal fibre contains all 23 copies of one mother node. Three translated squares are drawn, with one emphasized: check $(3,0)$ meets qubits $(36,10)$ and $(41,3)$, which both meet check $(7,3)$. The edge voltages are respectively 10, 3, 7, and 0. This is an incidence diagram, with positions chosen for clarity. (c) Ideal-syndrome recovery illustrated by the actual error $X_{(36,10)}$. The four displayed two-bit syndromes are computed from the physical stabilizer matrix; all other bits vanish. A matching estimate $\widehat E=X_{(36,10)}$ restores the logical state, either by applying the correction or by tracking a Pauli frame. In general recovery succeeds when $\widehat E^\dagger E\in S$. The cycle illustrates recovery with ideal stabilizer measurements.}
\label{fig:overview}
\end{figure*}

We applied this analysis to PFL77, a mother structure with 77 qubits and 22 check points in which every check has weight 14.
Figure~\ref{fig:overview} shows one pair of PFL77, its copies in a lift of degree 23, and the recovery from a single-qubit error.
We considered cyclic lifts, in which every permutation is a shift, and we call the shift amounts the voltages of the lift.
We first computed the exact distance for all nine frame assignments of PFL77 and all nonzero voltage assignments up to scaling at lift degrees three and five, which gives 90 codes.
The 90 distances show that the distance of the mother code alone does not determine the distance of a lift.
We then identified the cancellations that produce three of the short logical operators observed in these codes, with weights 5, 10, and 11.
The operator of weight 11 satisfies the two cancellation conditions for every voltage assignment obtained by reducing integer-valued labels modulo the lift degree, which proves $d\leq11$ for this family at every lift degree.

To find voltage assignments outside this family, we computed the integral homology of the complex formed by the check points, the qubits, and the pairs, and obtained $\Z^2\oplus\Z_{23}^2$.
As a result, every cyclic lift of PFL77 whose degree is not a multiple of 23 has $d\leq11$.
At lift degree 23, the two torsion factors supply additional voltage assignments, and we prove that each of them removes the operator of weight 11 on all 22 of its translated supports.
For one such assignment, a complete search yields a $\code{1771}{759}{d}$ code with check weight 14 and $d\geq12$, and an explicit logical operator of weight 16 gives $d\leq16$.

We organize the rest of this paper as follows.
Section~\ref{sec:construction} defines PFL and proves that its checks commute.
Section~\ref{sec:landscape} presents the 90 exact distances of the PFL77 lifts at degrees three and five.
Section~\ref{sec:cancellation} develops the cancellation conditions and proves the bound $d\leq11$.
Section~\ref{sec:torsion} computes the integral homology and identifies the voltage assignments that come from its torsion.
Section~\ref{sec:escape} certifies the distance bounds of the resulting code.
Section~\ref{sec:discussion} discusses how these results guide the choice of voltages.
Finally, Section~\ref{sec:methods} describes the computational methods, and the appendices give the explicit mother structure, the certificates, and additional controls.

\section{Paired-frame lifts}
\label{sec:construction}

\subsection{Mother structure and local Pauli frames}

We use the binary symplectic representation of Pauli operators~\cite{gottesman1997}. A Pauli word modulo phase is a vector in $\F_2^{2n}$, with $X=(1,0)$, $Z=(0,1)$, and $Y=(1,1)$ on each qubit. An isotropic stabilizer space $S$ encodes $k=n-\dim_{\F_2}S$ qubits, and its distance is
\begin{equation}
d=\min_{w\in S^\perp\setminus S}\wt(w),
\label{eq:distance}
\end{equation}
where weight counts nonidentity qubit positions.

A PFL mother structure consists of a set $V$ of check points, a collection $\cB$ of distinct blocks, and a pairing of the blocks shared by each pair of distinct points. Each block contains $b$ points, and each point belongs to $\rho$ blocks. A block $B\in\cB$ represents a physical qubit. Every point $v\in V$ supplies two check rows, whose local Pauli labels on $B\ni v$ are the rows of
\begin{equation}
F_{vB}=T^{t_{vB}},\qquad
T=\begin{pmatrix}0&1\\1&1\end{pmatrix},\qquad
t_{vB}\in\F_3.
\label{eq:frame}
\end{equation}
Since $T^3=I$, the three choices give the ordered pairs $(X,Z)$, $(Z,Y)$, and $(Y,X)$.

We require $\rho$ to be even. For every pair of points $u,v$, the common-block set is partitioned into pairs $(B,C)$, and the frame satisfies
\begin{equation}
t_{uB}-t_{vB}=t_{uC}-t_{vC}\pmod3.
\label{eq:frameflat}
\end{equation}
The pairing is part of the construction input. It specifies which two local contributions will cancel and therefore also determines the equations available to the lift.

\begin{proposition}[Paired commutation]
The two checks at every point, with local labels in Eq.~\eqref{eq:frame}, generate an isotropic binary space when $\rho$ is even and Eq.~\eqref{eq:frameflat} holds for every paired overlap.
\end{proposition}
\begin{proof}
Let $\Omega=\left(\begin{smallmatrix}0&1\\1&0\end{smallmatrix}\right)$. At one point, the two local rows have symplectic product one on every incident block, so the total product is $\rho\bmod2=0$. For two distinct points, the $2\times2$ matrix of local symplectic contributions on $B$ is $F_{uB}\Omega F_{vB}^{\mathsf T}$. Because $T$ is symplectic, this matrix depends only on $t_{uB}-t_{vB}$. Equation~\eqref{eq:frameflat} makes the contributions on $B$ and $C$ equal. Their sum vanishes over $\F_2$, and every common block occurs in exactly one pair.
\end{proof}

To obtain a stabilizer group, we choose Hermitian signs on an independent generating set and assign the redundant checks the signs of the corresponding products. This realizes the isotropic space without introducing $-I$.

\subsection{Lifts and local resources}

Let $\Sigma$ be a sheet set of size $\ell$. Associate a permutation $\pi_{vB}$ of $\Sigma$ with each incidence. The lifted check pair $(v,s)$ acts on the qubit $(B,\pi_{vB}(s))$ with the same mother frame. For each paired overlap impose
\begin{equation}
\pi_{vB}^{-1}\pi_{uB}=\pi_{vC}^{-1}\pi_{uC}.
\label{eq:permutationflat}
\end{equation}
Two check copies then intersect on $B$ precisely when they also intersect on $C$. The previous commutation proof applies to every such intersection. Copies of the same check point have disjoint support, and the two rows within one copy commute by the evenness of $\rho$.

For a cyclic lift we take $\Sigma=\Z_\ell$ and
\begin{equation}
\pi_{vB}(s)=s+z_{vB}.
\end{equation}
Equation~\eqref{eq:permutationflat} becomes
\begin{equation}
z_{uB}-z_{vB}=z_{uC}-z_{vC}\pmod\ell.
\label{eq:voltageflat}
\end{equation}
Thus the same paired square constrains the Pauli-frame difference and the sheet displacement, in different coefficient groups.

The complete binary generating table has
\begin{align}
n&=|\cB|\ell=\frac{|V|\rho}{b}\ell, & r&=2|V|\ell,\nonumber\\
w&=\rho, & J&=2b,\label{eq:resources}\\
R_{\mathrm{des}}&=1-\frac{r}{n}=1-\frac{2b}{\rho}=1-\frac{J}{w}.\nonumber
\end{align}
Here $w$ is the weight of each supplied check and $J$ counts participation in both rows of each incident check point. Linear dependencies can raise the actual rate above $R_{\mathrm{des}}$. Nine constructed mother structures cover weights $6,8,10,12,14$ and several participation values, as shown in Fig.~\ref{fig:architecture}(c) and tabulated in Appendix~\ref{app:controls}.

\subsection{The mother pairing complex}

The incidence graph has vertex set $V\sqcup\cB$, with an edge for every incidence $(v,B)$. Attach a square to the cycle $u-B-v-C-u$ for each paired overlap. Denote the resulting two-dimensional complex by $K$. Equations~\eqref{eq:frameflat} and \eqref{eq:voltageflat} say that the corresponding edge labels have zero sum on every attached square.

A change of basis in the two checks at a point and a local $C_3$ Clifford transformation on a block remove frame labels along a spanning tree. Sheet translations provide the analogous gauge freedom for cyclic voltages. In this tree gauge, flat labels with values in an Abelian group $G$ are described by $\Hom(H_1(K;\Z),G)$. In particular, mother frames take $G=\F_3$, whereas cyclic voltages take $G=\Z_\ell$. We call a homomorphism to $\Z$ an \emph{integer character}. Reducing integer characters modulo $\ell$ gives a distinguished cyclic-voltage subfamily. The distinction between this subfamily and all flat cyclic voltages becomes decisive in Sec.~\ref{sec:torsion}.

Our central mother structure, PFL77, has 22 points and 77 blocks of size four, with every point in 14 blocks and every pair of points in exactly two blocks. Its pairing is therefore unique. It has $w=14$, $J=8$, and design rate $3/7$. A compact construction from four cyclic starter blocks is given in Appendix~\ref{app:mother}. Its tree-gauge mother-frame space is two dimensional, giving nine assignments. Throughout the PFL77 analysis, the frame is pulled back from this mother structure to each sheet.

\begin{figure*}[tp]
\includegraphics[width=\textwidth]{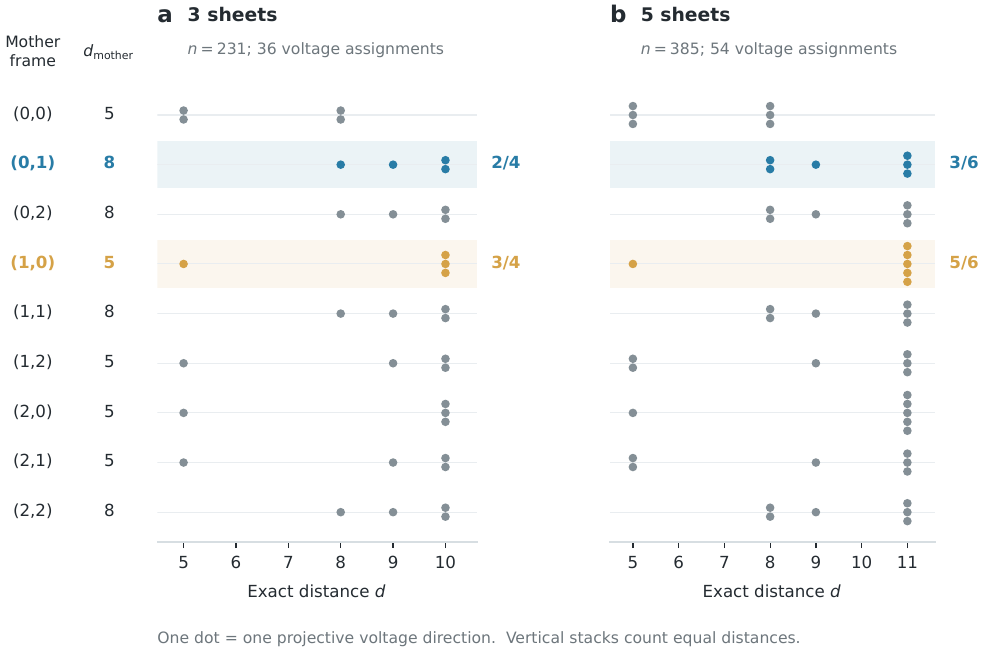}
\caption{Exact distances across all 90 PFL77 frame--voltage inputs, shown as per-frame distributions. Each dot represents one projective voltage direction; vertically stacked dots have the same exact distance. The left columns give the mother frame and its distance. (a) All four voltage directions for each frame at three sheets. (b) All six directions at five sheets. Orange highlights the original frame $(1,0)$, whose mother distance is five; blue highlights $(0,1)$, whose mother distance is eight. Fractions beside the rightmost stacks count the directions reaching the maximum distance at that lift degree: $3/4$ versus $2/4$ at three sheets and $5/6$ versus $3/6$ at five sheets. All inputs have $w=14$ and $J=8$. Individual voltage coordinates and encoded-qubit counts are retained in the machine-readable catalogue.}
\label{fig:landscape}
\end{figure*}

\section{An exact finite distance landscape}
\label{sec:landscape}

At lift degrees $p=3$ and $p=5$, the flat voltage space in tree gauge is two dimensional. A nonzero voltage gives a connected cover, and multiplication by a nonzero scalar is a global sheet relabeling. We therefore enumerate the projective representatives $(0,1)$ and $(1,a)$, $a\in\F_p$. Combining them with the nine mother frames produces 36 three-sheet and 54 five-sheet inputs. Every distance in this 90-input catalogue has matching lower and upper bounds. Figure~\ref{fig:landscape} shows the complete landscape, together with the nine mother codes.

The mother codes already demonstrate a direct role for the Pauli labels. With the original frame $f=(1,0)$, the code is $\code{77}{33}{5}$. Changing only the frame to $f=(0,1)$ gives $\code{77}{33}{8}$. The number of physical and logical qubits, incidence structure, check weight, and participation are identical. The zero frame has $k=35$ and distance five; among the eight nonzero frames, four have distance five and four have distance eight.

The lift adds another independent choice with a measurable effect. Fixing the original frame $f=(1,0)$, the three-sheet voltage $(1,0)$ gives distance five, whereas the other three projective directions give distance ten. At five sheets, the same frame gives distance five for $(1,0)$ and distance eleven for each of the other five directions. Across the complete catalogue, the three-sheet distance multiplicities are
\begin{equation}
(N_5,N_8,N_9,N_{10})=(6,6,6,18),
\label{eq:threecounts}
\end{equation}
and the five-sheet multiplicities are
\begin{equation}
(N_5,N_8,N_9,N_{11})=(9,11,6,28).
\label{eq:fivecounts}
\end{equation}
These counts describe parameter assignments; equivalent assignments remain separately represented in the figure.

The comparison between the two mother frames is especially informative. The distance-five frame $(1,0)$ reaches the best three-sheet distance in three of four directions and the best five-sheet distance in five of six. The distance-eight frame $(0,1)$ reaches those distances in two of four and three of six directions, respectively. Selecting mother codes solely by their distance would therefore discard a branch with many effective lift directions. What matters is how a short mother logical cancels and whether that cancellation survives the sheet permutation.

The exact plateaus at ten and eleven make this question concrete. Each upper bound comes with an actual logical word on the expanded matrix. We next use these words to identify their cancellation networks and derive bounds that hold beyond the finite catalogue.

\begin{figure*}[tp]
\includegraphics[width=\textwidth]{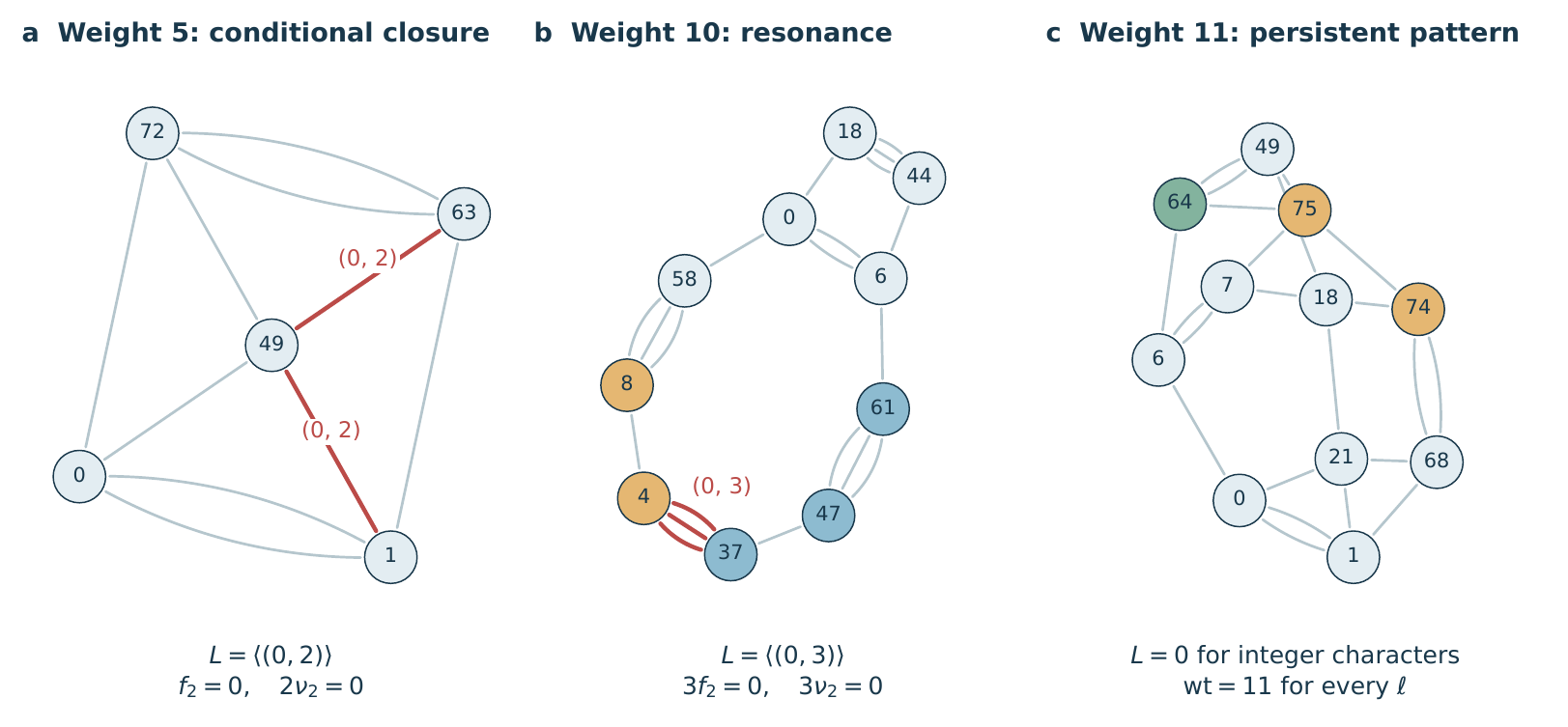}
\caption{Three actual cancellation networks. Vertices are mother-block labels, and edges pair syndrome contributions. Node colors give the integer potential $m_B$: gray 0, orange $-1$, blue 1, and green 2. Sheets are $m_B\nu_2$ and Pauli labels are $\omega^{m_Bf_2}$. Red edges show nonzero integer residuals, up to sign. (a) A class-A weight-five pattern with response subgroup $\langle(0,2)\rangle$. (b) A weight-ten pattern with subgroup $\langle(0,3)\rangle$, which closes for every three-sheet voltage. (c) The weight-eleven pattern has zero response under every integer character and gives Theorem~\ref{thm:obstruction}. Its closed paths can nevertheless carry torsion in the full homology of $K$.}
\label{fig:motifs}
\end{figure*}

\section{Cancellation networks and short-logical obstructions}
\label{sec:cancellation}

\subsection{Local contributions and a closed-path criterion}

Represent the nonzero Pauli labels by $1,\omega,\omega^2\in\F_4$, where $X=1$, $Z=\omega$, $Y=\omega^2$, and $\omega^2+\omega+1=0$~\cite{calderbank1996gf4}. An error $a_B=\omega^{l_B}$ on qubit $(B,u_B)$ reaches check copy
\begin{equation}
(v,s),\qquad s=u_B-z_{vB},
\end{equation}
with paired-check syndrome represented by $\omega^{-t_{vB}}a_B$. Vanishing of the two binary syndromes is equivalent to vanishing of the sum of these $\F_4$ contributions at every check copy.

Consider a support that occupies one sheet of each of several distinct mother blocks. Pair contributions at each incident mother point, and form a graph whose vertices are the occupied blocks and whose edges are these pairs. An edge $B\to C$ through point $v$ cancels precisely when
\begin{align}
l_C-l_B&=t_{vC}-t_{vB}\pmod3,\label{eq:directionclosure}\\
u_C-u_B&=z_{vC}-z_{vB}\pmod\ell.\label{eq:sheetclosure}
\end{align}
This \emph{cancellation graph} records the mechanism by which a particular error pattern becomes invisible to the checks.

\begin{proposition}[Cancellation criterion]
Fix a cancellation graph with one nonzero Pauli on one sheet of each occupied mother block. Its pairwise cancellations can be realized if and only if the frame and voltage increments sum to zero around every graph cycle.
\label{prop:closure}
\end{proposition}
\begin{proof}
Choose a spanning forest of the cancellation graph. The Pauli exponent and sheet coordinate at each root are arbitrary. Equations~\eqref{eq:directionclosure} and \eqref{eq:sheetclosure} then determine them along every forest edge. A remaining edge is satisfied precisely when the sum of increments on its fundamental cycle is zero. These cycles generate the full cycle space, so their vanishing is both necessary and sufficient.
\end{proof}

Each cancellation edge maps to the path $B-v-C$ in the incidence graph. Consequently, a closed cancellation path determines a class in $H_1(K;\Z)$. Proposition~\ref{prop:closure} states that both label homomorphisms must annihilate the subgroup generated by these classes.

For the integer-character subfamily of PFL77, let $A,B$ be the saved primitive basis of integer characters and write
\begin{align}
t&=f_1A+f_2B\pmod3,\label{eq:integerframe}\\
z&=\nu_1A+\nu_2B\pmod\ell.\label{eq:integervoltage}
\end{align}
Let $L\subseteq\Z^2$ be generated by the cycle responses under $(A,B)$. The criterion becomes
\begin{equation}
Lf=0\pmod3,\qquad L\nu=0\pmod\ell.
\label{eq:Lcriterion}
\end{equation}
The same integer responses thus control directional and sheet closure. Figure~\ref{fig:motifs} shows three representative networks whose response subgroups distinguish the short-logical mechanisms.

\subsection{Certifying logical nontriviality}

Zero syndrome places a word in $S^\perp$. To establish a distance upper bound, it must also lie outside $S$. The PFL construction supplies a simple certificate for odd-weight words. Applying the same order-three Pauli rotation $T$ to every qubit maps the first row at each check point to the second, and the second to their sum. Hence $S$ and $S^\perp$ are both invariant under this action.

\begin{lemma}[Odd-weight logicals]
Every odd-weight word in $S^\perp$ is a nontrivial logical operator.
\label{lem:odd}
\end{lemma}
\begin{proof}
At every occupied qubit, $w$ and $Tw$ carry different nonzero Pauli labels and anticommute. Therefore
\begin{equation}
\langle w,Tw\rangle_s=\wt(w)\bmod2=1.
\end{equation}
Since $Tw\in S^\perp$ and every stabilizer commutes with every element of $S^\perp$, it follows that $w\notin S$.
\end{proof}

This lemma turns the weight-five and weight-eleven cancellation patterns below into logical operators without a large-matrix membership calculation. The even-weight pattern is handled by an explicit anticommuting normalizer partner.

\subsection{Complete weight-five conditions}

A necessary condition for a lifted kernel word is that its set of occupied mother blocks contain no check point incident to exactly one of those blocks. Indeed, errors on different sheets of that single block reach distinct copies of the check point through a permutation. At least one nonzero contribution is then left uncanceled. A complete mother-support enumeration finds no such support of size at most four. This proves that every legal permutation lift of this mother support, with invertible local frames, has no nonzero kernel word of weight at most four.

Any weight-five kernel word must therefore occupy five distinct mother blocks, one sheet each. Summing the lifted syndromes over sheets projects it to a weight-five mother kernel word because the frame is pulled back from the mother. Among the $\binom{77}{5}=19\,757\,815$ five-block subsets, 88 avoid a degree-one point. Exactly 44 admit nonzero Pauli labels for at least one of the nine mother frames. Each of these 44 supports has exactly two occupied blocks at every incident point, so its cancellation pairing is unique. The other 44 supports contain three-term intersections but admit no mother kernel labeling in this frame space.

The 44 valid supports split into four classes of 11, listed in Table~\ref{tab:five}. These classes exhaust the possible weight-five lifted words. Applying Eq.~\eqref{eq:Lcriterion} and Lemma~\ref{lem:odd} gives the exact condition
\begin{align}
d=5\quad\Longleftrightarrow\quad
&\bigl[f_2=0\ \land\ 2\nu_2=0\bigr]\nonumber\\
&\lor\bigl[f_1+f_2=0\ \land\nonumber\\
&\hspace{13mm}(\nu_1+\nu_2=0\ \lor\ \nu_1+4\nu_2=0)\bigr],
\label{eq:exactfive}
\end{align}
where frame equalities are modulo three and voltage equalities modulo $\ell$. The fourth class is contained in the first branch of this union. Equation~\eqref{eq:exactfive} predicts all 15 distance-five points in Fig.~\ref{fig:landscape}.

\begin{table}[tbp]
\caption{Complete weight-five support classes for the integer-character PFL77 subfamily. Each class contains 11 supports. Frame conditions are in $\F_3$ and voltage conditions in $\Z_\ell$.}
\label{tab:five}
\begin{ruledtabular}
\begin{tabular}{clll}
Class & Response subgroup $L$ & Frame & Voltage\\
\hline
A & $\langle(0,2)\rangle$ & $f_2=0$ & $2\nu_2=0$\\
B & $\langle(1,1)\rangle$ & $f_1+f_2=0$ & $\nu_1+\nu_2=0$\\
C & $\langle(1,4)\rangle$ & $f_1+f_2=0$ & $\nu_1+4\nu_2=0$\\
D & $\Z^2$ & $f=0$ & $\nu=0$
\end{tabular}
\end{ruledtabular}
\end{table}

The representative of class A in Fig.~\ref{fig:motifs}(a) uses blocks $\{0,1,49,63,72\}$. Its only independent integer response is $(0,2)$. With the root Pauli fixed to $X$, all five errors can be placed on the same sheet, and closure requires $2f_2=0$ and $2\nu_2=0$. For the original frame $(1,0)$ and an odd prime lift degree, choosing $\nu_2\ne0$ destroys this class. The classification supplies the corresponding conditions for all other weight-five supports at once.

\subsection{A three-sheet resonance at weight ten}

The 18 weight-ten witnesses in the three-sheet catalogue have cancellation response subgroup $\langle(0,3)\rangle$. One representative is shown in Fig.~\ref{fig:motifs}(b). Its node potentials are $P_B=(0,m_B)$, with
\begin{equation}
\begin{array}{c|l}
m_B & B\\ \hline
0 & 0,6,18,44,58\\
-1 & 4,8\\
1 & 37,47,61 .
\end{array}
\label{eq:tenpotential}
\end{equation}
Assign Pauli $\omega^{m_Bf_2}$ and sheet $m_B\nu_2$. Its directional closure condition $3f_2=0$ is automatic in $\F_3$; its sheet condition is
\begin{equation}
3\nu_2=0\pmod\ell.
\label{eq:tenclosure}
\end{equation}

For every mother frame, an explicitly verified mother normalizer word anticommutes with this ten-block word. Repeat that partner on every sheet. Each lifted check receives the same total contribution as its mother check, so the partner remains in the lifted normalizer. The ten-block word occupies one sheet per block, and its symplectic product with the repeated partner remains one, independently of $\ell$. Thus the ten-block word is logical whenever Eq.~\eqref{eq:tenclosure} holds.

Every three-sheet voltage satisfies this equation, proving a uniform $d\leq10$ bound for the three-sheet subfamily. At five sheets with $\nu_2\ne0$, the same network does not close. The arithmetic of this single pattern therefore explains the three-sheet ceiling and its removal at five sheets. The full distance still depends on the other logical patterns, including the weight-eight and weight-nine words present in Fig.~\ref{fig:landscape}.

\subsection{A weight-eleven obstruction at every lift degree}

The weight-eleven pattern is qualitatively different. In Fig.~\ref{fig:motifs}(c), every cycle response under the two integer characters vanishes before reduction modulo the lift degree. Define the potentials
\begin{equation}
\begin{array}{c|l}
m_B & B\\ \hline
0 & 0,1,6,7,18,21,49,68\\
2 & 64\\
-1 & 74,75
\end{array}
\label{eq:elevenpotential}
\end{equation}
and let $P_B=(0,m_B)$ and $E_{vB}=(A_{vB},B_{vB})$. At every mother check point, each integer pair in the multiset
\begin{equation}
\{P_B-E_{vB}: B\text{ in the support},\ v\in B\}
\label{eq:integralidentity}
\end{equation}
has even multiplicity. Appendix~\ref{app:certificates} gives the entire nonempty list. This is an integral cancellation identity.

\begin{theorem}[Uniform integer-character obstruction]
\label{thm:obstruction}
Fix the PFL77 mother support and pairing. For every mother $C_3$ frame, every positive lift degree $\ell$, and every cyclic voltage generated by the integer characters $A,B$, the lifted code satisfies $d\leq11$.
\end{theorem}
\begin{proof}
For the 11 blocks in Eq.~\eqref{eq:elevenpotential}, choose
\begin{equation}
a_B=\omega^{P_B\cdot f},\qquad
u_B=P_B\cdot\nu\pmod\ell.
\label{eq:universalword}
\end{equation}
At check point $v$, two equal pairs $P_B-E_{vB}$ give both the same check-sheet coordinate $(P_B-E_{vB})\cdot\nu$ and the same syndrome contribution $\omega^{(P_B-E_{vB})\cdot f}$. Equation~\eqref{eq:integralidentity} therefore pairs all contributions exactly, for every modulus and every parameter choice. The 11 mother blocks are distinct, so the resulting word always has weight 11. It is a nontrivial logical by Lemma~\ref{lem:odd}.
\end{proof}

The theorem includes composite and even lift degrees and disconnected inputs. Its significance is that the finite distance-eleven plateau follows from an identity that survives arbitrary growth of the cover. Within the integer-character family, increasing the degree, changing the voltage ratio, or changing the mother frame cannot remove this word. To obtain a larger distance, a voltage must detect information on these closed paths that the two integer characters miss.

\begin{figure*}[tp]
\includegraphics[width=\textwidth]{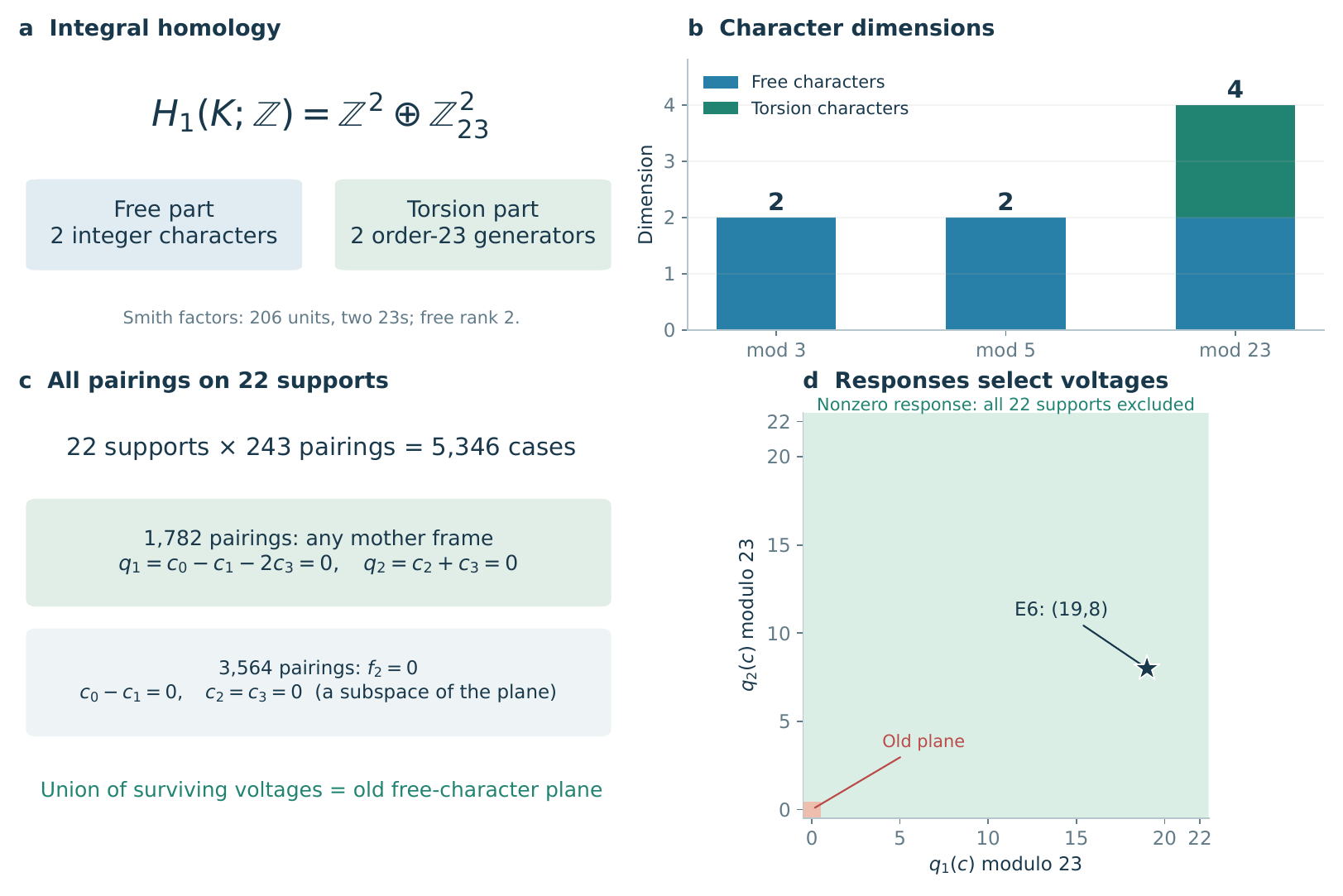}
\caption{Integral torsion supplies the voltage directions needed to remove the persistent pattern. (a) Homology of the mother pairing complex. (b) Character-space dimensions modulo three, five, and 23. (c) Complete classification of the 5,346 pairing graphs on the 22 translated weight-eleven supports. (d) Responses $(q_1,q_2)$ from Eq.~\eqref{eq:freeplane}; the old integer-character plane maps to the origin, and every nonzero response excludes all 22 supports. The star is the response $(19,8)$ of the final degree-23 construction. Response pairs in (d) are not projective-direction counts.}
\label{fig:torsion}
\end{figure*}

\section{Torsion-sensitive cyclic voltages}
\label{sec:torsion}

\subsection{Integral homology reveals two additional directions}

The distinction between vanishing integer-character response and a trivial integral homology class is controlled by torsion. The PFL77 incidence graph has 99 vertices and 308 edges. Contracting a spanning tree leaves 210 edge variables, subject to 231 square relations. Exact integer elimination gives 206 unit Smith factors and two factors equal to 23, leaving free rank two. Hence
\begin{equation}
H_1(K;\Z)\cong\Z^2\oplus\Z_{23}\oplus\Z_{23}.
\label{eq:homology}
\end{equation}
The elimination certificate is described in Appendix~\ref{app:smith}.

An integer character annihilates every finite-order element because its target $\Z$ has no torsion. The response $L=0$ of the persistent weight-eleven network therefore means that its cycles vanish in the free quotient, while allowing nonzero torsion classes. This identifies the specific information omitted by the old voltage parameterization.

\begin{corollary}
For $\gcd(\ell,23)=1$, every flat cyclic voltage on the fixed PFL77 pairing complex obeys the upper bound $d\leq11$, for every pulled-back mother $C_3$ frame.
\label{cor:coprime}
\end{corollary}
\begin{proof}
Every homomorphism from $\Z_{23}$ to $\Z_\ell$ is zero when the orders are coprime. Equation~\eqref{eq:homology} then implies that every flat voltage is generated by reductions of the two primitive integer characters. Apply Theorem~\ref{thm:obstruction}.
\end{proof}

At degree 23, the situation changes. The flat voltage space is
\begin{equation}
\Hom(H_1(K;\Z),\F_{23})\cong\F_{23}^4.
\end{equation}
Its nonzero projective directions number
\begin{equation}
\frac{23^4-1}{23-1}=12\,720.
\end{equation}
Only 24 lie in the plane generated by the two integer characters. Thus 12,696 directions can respond to the additional finite-order information. Figure~\ref{fig:torsion}(a,b) shows how the full integral calculation exposes directions absent from the degree-three and degree-five scans.

\subsection{Complete elimination of the translated weight-eleven supports}

Breaking the fixed pairing used in a witness does not by itself eliminate its support: the Pauli labels, sheet positions, or local pairings might be rearranged. We therefore analyze all realizations on the 22 distinct mother supports obtained by translating the weight-eleven support under the cyclic mother-point action.

Each support meets 12 mother check points in two blocks and five points in four blocks. At a two-block point the pairing is forced. At a four-block point, a zero sum of four nonzero $\F_4$ contributions, grouped into check copies, can always be partitioned into equal pairs. A singleton cannot cancel; a triple would leave an uncanceled singleton; and a zero sum of four nonzero elements of $\F_4$ has even multiplicity of each label. There are three pairings of four terms. Consequently, all possible weight-eleven realizations on each support are covered by $3^5=243$ pairing graphs, for a total of 5,346.

Use the saved basis of the four-dimensional voltage space and write its coordinates as $c=(c_0,c_1,c_2,c_3)$. The integer characters have coordinates
\begin{equation}
a=(1,1,0,0),\qquad b=(2,0,22,1).
\label{eq:freebasis}
\end{equation}
Their span is the plane
\begin{align}
q_1(c)&=c_0-c_1-2c_3=0,\nonumber\\
q_2(c)&=c_2+c_3=0\pmod{23}.
\label{eq:freeplane}
\end{align}
The exact cycle equations of all 5,346 pairing graphs reduce to two constraint classes, shown in Table~\ref{tab:pairings}.

\begin{table}[tbp]
\caption{Complete pairing classification on the 22 translated weight-eleven supports. Voltage equations are modulo 23 and frame equations modulo three. The second row's voltage space is contained in the first row's plane.}
\label{tab:pairings}
\begin{ruledtabular}
\begin{tabular}{rll}
Pairings & Frame condition & Voltage conditions\\
\hline
1782 & None & $q_1(c)=q_2(c)=0$\\
3564 & $f_2=0$ & $c_0-c_1=0,\ c_2=c_3=0$
\end{tabular}
\end{ruledtabular}
\end{table}

\begin{theorem}[Translated-support criterion]
\label{thm:supports}
For any of the nine mother frames at cyclic lift degree 23, a weight-eleven logical supported on one sheet of each block of at least one of the 22 translated mother supports exists if and only if $q_1(c)=q_2(c)=0$.
\end{theorem}
\begin{proof}
Every such word admits one of the enumerated pairing graphs by the preceding four-term argument. The cycle criterion and Table~\ref{tab:pairings} therefore place its voltage in the plane~\eqref{eq:freeplane}. Conversely, any voltage in that plane is an integer-character voltage, for which Eq.~\eqref{eq:universalword} constructs the original weight-eleven word for every mother frame. Its weight is odd, so it is logical by Lemma~\ref{lem:odd}.
\end{proof}

The two responses $(q_1,q_2)$ give a direct voltage-selection rule. A nonzero response eliminates all 22 supports, including their alternative local pairings and sheet assignments. Figure~\ref{fig:torsion}(d) displays this rule in the response plane. The remaining task is to choose a suitable direction and certify that no other support produces an equally short logical.

\begin{figure*}[tp]
\includegraphics[width=\textwidth]{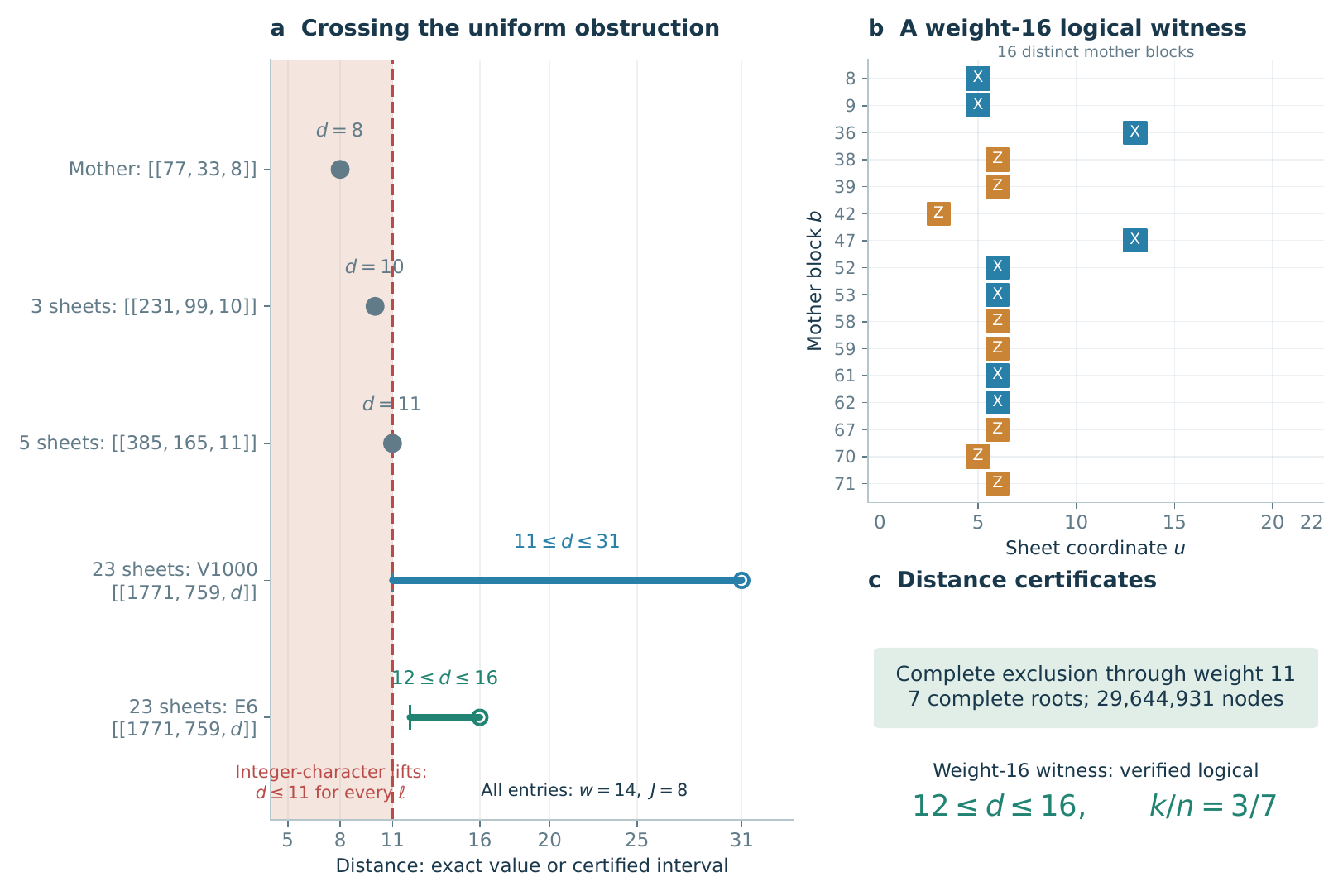}
\caption{A certified escape from the integer-character obstruction. (a) Exact distances for mother, three-sheet, and five-sheet representatives, and certified intervals for two degree-23 directions. All displayed representatives use $f=(0,1)$; the three- and five-sheet examples use $\nu=(1,1)$. V1000 denotes $c=(1,0,0,0)$, and E6 denotes Eq.~\eqref{eq:E6}. The dashed line is the uniform integer-character upper bound, valid at every lift degree. (b) The actual weight-16 logical witness for E6, resolved by mother block, sheet, and Pauli label. (c) Complete exclusion through weight 11 and the weight-16 witness give $12\leq d\leq16$. All displayed codes have $w=14$ and $J=8$.}
\label{fig:escape}
\end{figure*}

\section{A certified code beyond the obstruction}
\label{sec:escape}

\subsection{A degree-23 direction compatible with symmetry}

Fix the mother frame to $f=(0,1)$ and choose
\begin{equation}
c=(20,22,7,1)\in\F_{23}^4.
\label{eq:E6}
\end{equation}
This direction has responses
\begin{equation}
(q_1(c),q_2(c))=(19,8),
\end{equation}
so it lies outside the old plane. It is also a voltage eigenvector compatible with mother-point translation by two, with eigenvalue six. The compatibility lifts that mother symmetry to a permutation of physical qubits accompanied by local $C_3$ rotations. This monomial action is verified on the actual stabilizer row space.

The expanded code is connected and has
\begin{align}
n&=77\cdot23=1771,\nonumber\\
\rank S&=1012,\qquad k=759,\label{eq:E6parameters}\\
w&=14,\qquad J=8,\qquad k/n=3/7.\nonumber
\end{align}
Thus the lift retains the local resources and design rate of the mother construction. The complete incidence labels and binary matrix are included in the accompanying data.

\subsection{Distance certification}

The verified monomial symmetry, combined with deck translations of the 23 sheets, partitions the physical qubits into seven orbits of size 253. We reorder the qubits by these orbits. Any nonzero logical can be moved so that its first occupied orbit contains its representative root, and the global order-three Pauli action fixes the root's nonzero label. Searching the seven roots with the corresponding orbit-prefix restrictions therefore covers all possible logical supports.

A complete grouped-$\F_4$ search excludes all nontrivial logical operators of weight at most 11. It completes all seven root searches and visits 29,644,931 nodes. Hence
\begin{equation}
d\geq12.
\label{eq:E6lower}
\end{equation}
An explicit weight-16 word, shown in Fig.~\ref{fig:escape}(b), has zero syndrome and lies outside the stabilizer row space, giving $d\leq16$. Together these yield
\begin{equation}
\boxed{\code{1771}{759}{d},\qquad 12\leq d\leq16.}
\label{eq:result}
\end{equation}
The witness occupies 16 distinct mother blocks; its physical positions and Pauli labels are listed in Appendix~\ref{app:certificates}.

Figure~\ref{fig:escape}(a) places this interval alongside the best small-lift representatives with the same mother frame. It also records the first tested degree-23 direction, $c=(1,0,0,0)$, whose completed lower-bound search and logical witness give $11\leq d\leq31$. Both degree-23 directions remove the 22 translated supports. For the direction in Eq.~\eqref{eq:E6}, the symmetry-reduced full search establishes the stronger statement that \emph{every} logical has weight at least 12.

\subsection{A strict separation of voltage families}

The result in Eq.~\eqref{eq:result} crosses a uniform obstruction. Every integer-character voltage on this mother structure obeys $d\leq11$ at every degree, while the direction in Eq.~\eqref{eq:E6} attains $d\geq12$. In particular, all integer-character voltages at the same degree 23 are subject to the upper bound. The difference is therefore already present at fixed mother structure, fixed frame, fixed number of sheets, and fixed local degrees.

The lift group in this construction remains the cyclic group $C_{23}$. The successful change is that its voltage homomorphism detects finite-order cycle information that integer characters annihilate. The sequence of results thus identifies a structural cause of a distance plateau and uses that cause to select an explicit code outside the plateau.

\section{Discussion}
\label{sec:discussion}

The physical content of the cancellation description is that local checks see the sum of error contributions arriving at each check copy. A nontrivial logical is a globally consistent way of making all these sums vanish. Its support specifies where the errors occur, while its Pauli labels specify how their contributions combine. The frame and voltage transport these two kinds of information along the same network. This explains why identical support graphs and identical degree parameters can support different distances, as the mother-frame comparison demonstrates directly.

The three short-logical mechanisms distinguish different ways a lift can fail to enlarge the protected scale. Weight-five patterns survive on explicit intersections of frame and voltage constraints. The weight-ten pattern exploits a resonance between a threefold return displacement and the lift modulus. The persistent weight-eleven pattern is invisible to the entire free-character sector, making a change of representation necessary. In the last case, integral torsion supplies the required additional responses. Here $H_1(K;\Z)$ describes transport labels on the mother pairing complex; the link to quantum logical operators is established by the cancellation criterion and the nonstabilizer certificates.

Integral homology and torsion also play a role in homological quantum rotor codes, where they determine encoded finite- and infinite-dimensional logical systems~\cite{vuillot2024}. In the present qubit construction, the role is different and concrete: torsion selects cyclic voltages that destroy a specified low-weight logical mechanism. The actual logical-qubit count follows from the binary stabilizer rank, and the distance follows from the resulting normalizer structure.

The analysis suggests a design procedure. First, extract short logical words together with their local cancellation patterns. Second, compute the full integral relation structure of the mother pairing complex, retaining both its free and torsion parts. Third, evaluate the pattern cycles in the available voltage representations and choose directions outside their survival constraints. Finally, retain useful symmetries when possible and certify the distance on the expanded matrix. Mother distance is one observable in this procedure; the more informative input is the set of ways in which its short logicals close.

The present criterion treats pairwise cancellation networks with one sheet per occupied mother block. Three-term $\F_4$ cancellations, such as those occurring in weight-nine witnesses, provide a natural next target: their local relation $1+\omega+\omega^2=0$ carries information beyond pairwise equality. Another direction is to determine which families of mother complexes admit voltage choices that eliminate successively larger sets of short supports. These questions connect the finite obstruction-removal mechanism to the broader problem of obtaining distance growth while keeping check weight and participation bounded.

PFL therefore provides both a constructive stabilizer interface and a way to reason backward from its logical errors. For PFL77, the complete argument runs from a universal weight-eleven cancellation identity, through two order-23 torsion factors, to a certified code with distance at least 12. The resulting separation shows that a short-logical obstruction can supply the information needed to design its own removal.

\section{Computational methods}
\label{sec:methods}

\subsection{Construction, parameter coverage, and equivalence}

All matrices are constructed from explicit mother blocks, common-block pairings, incidence orderings, and edge labels. We verify every commutator, the binary rank, row weight, total participation, and connectedness on the expanded matrices. The two integer-character basis vectors satisfy all square relations and contain a unimodular two-coordinate minor, verifying that they span the full integer-character lattice. The four degree-23 basis vectors satisfy the original square relations and form the identity on four saved free coordinates.

The degree-three and degree-five catalogues enumerate every mother frame and every nonzero projective voltage direction. Verified local-Clifford and qubit-permutation maps connect 90 inputs into 31 certified equivalence groups, which are used to transfer distances and witnesses. This grouping is used computationally; every input is represented by one dot in Fig.~\ref{fig:landscape}. Exact distances require both a completed exclusion below the stated distance and a validated logical word at that distance.

\subsection{Finite support enumeration and exact algebra}

Mother-support enumeration examines every subset through size five using incidence masks. A second, full-Pauli meet-in-the-middle enumeration independently reconstructs the weight-five mother words. The two results agree on the supports and frame-dependent labelings. The absence of smaller stopping supports and the pulled-back frame condition make this mother enumeration sufficient for the lifted weight-five classification.

All cycle responses, node-potential identities, anticommuting partner checks, integer elimination steps, and degree-23 pairing classifications use exact arithmetic. The 5,346 pairing graphs are regenerated from the original supports in a separate verification implementation. This reconstruction checks both constraint classes and their counts, including all nine mother frames. No distance search is needed for Theorems~\ref{thm:obstruction} and \ref{thm:supports} once their finite structural certificates have been checked.

\subsection{Distance bounds and physical witnesses}

The lower-bound engine searches sparse Pauli assignments through their grouped $\F_4$ check contributions. The root problems together contain a representative of any minimum-weight nontrivial logical. Syndrome-driven branching and admissible completion bounds eliminate branches that cannot close within the weight budget. The engine also prunes a branch when every completion can be shortened by adding an actual stabilizer: such a branch cannot contain a globally minimal logical, since stabilizer addition preserves logical nontriviality. A completed search with no nonstabilizer word through weight $B$ establishes $d\geq B+1$; unfinished roots do not raise the lower bound.

Upper-bound words are obtained from exact searches and from syndrome collisions using belief propagation with localized statistics decoding~\cite{hillmann2025}. If two Pauli assignments produce the same syndrome, their product is a kernel word; a stabilizer-membership test determines whether it is logical. Stabilizer multiplication is also used to reduce its weight. Every reported witness is checked for its physical Pauli weight, zero syndrome, and nonmembership in the actual binary stabilizer row space.

For the final degree-23 instance, independent reconstruction verifies the physical matrix, monomial and deck symmetries, seven-orbit root coverage, and reordered search inputs. The complete weight-11 exclusion uses a frozen grouped-$\F_4$ kernel and its recorded completion receipts. The certification assumes the correctness of this reviewed search kernel; the full exclusion has not been repeated with a second distance algorithm or exported as a stepwise unsatisfiability proof. Source, executable, input, and matrix hashes accompany the result. This specifies the computational basis of the lower bound separately from the exact structural arguments.

\subsection{Data and reproducibility}

The accompanying source package contains the mother structure, integer and degree-23 voltage bases, finite catalogues, logical motifs, integral relation certificate, pairing classification, complete degree-23 matrices, distance receipts, and logical witnesses. A source manifest identifies the frozen research inputs by SHA256. The figures are generated from these inputs. A standalone verification script checks their consistency with the manuscript, reconstructs the key physical word, and confirms the finite parameter counts; the research-source index provides the original structural and search entry points.

\appendix

\section{Explicit mother structure and conventions}
\label{app:mother}

Let the mother points be $\Z_{22}$. Translate the four starter blocks
\begin{equation}
\begin{split}
&\{0,1,4,18\},\qquad \{0,1,7,9\},\\
&\{0,2,12,15\},\qquad \{0,5,11,16\}
\end{split}
\label{eq:starters}
\end{equation}
by every element of $\Z_{22}$ and retain distinct blocks. The first three translation orbits have size 22 and the fourth has size 11, giving 77 blocks. Sort the points within each block and then sort the blocks lexicographically. This fixes the zero-based block labels used in the figures, potentials, and witness table. Every point occurs in 14 blocks, and each unordered point pair occurs in exactly two blocks.

The incidence order lists the points of block 0, then those of block 1, and so on. The saved spanning tree has 98 edges. For a paired square $(u,B,v,C)$ the relation is the signed sum of its four incidence edges; this fixes the sign convention in Eqs.~\eqref{eq:frameflat} and \eqref{eq:voltageflat}. Both integer characters are zero on the tree. Their full edge arrays and the full degree-23 basis are supplied in machine-readable form, together with the tree-edge list, so the coordinate vectors in the main text determine explicit matrices.

The grouped-$\F_4$ description uses one equation per point-sheet pair. The complete binary generating table uses two rows per such pair. Both describe the same zero-syndrome condition. For PFL77 this gives $22\ell$ grouped equations and $44\ell$ binary rows. At degree 23, the 1012 binary rows are independent. A cyclic sheet translation acts as $(B,u)\mapsto(B,u+1)$, and the global $C_3$ action cycles $X,Z,Y$ on each physical qubit.

\section{Explicit short-logical certificates}
\label{app:certificates}

\subsection{The integral weight-eleven identity}

Table~\ref{tab:integralidentity} evaluates Eq.~\eqref{eq:integralidentity} at every nonempty check point for the potentials in Eq.~\eqref{eq:elevenpotential}. Every listed multiplicity is even. The table makes the uniform upper bound directly checkable from the mother input and the two integer-character arrays: matching integer pairs produce identical syndrome contributions at identical check-sheet positions for all choices of frame, voltage, and modulus.

\begin{table}[tbp]
\caption{Complete integral cancellation identity for the eleven-block support. The superscript denotes multiplicity in the multiset $\{P_B-E_{vB}\}$. Points omitted from the table meet no occupied block.}
\label{tab:integralidentity}
\begin{ruledtabular}
\begin{tabular}{cl@{\qquad}cl}
Point $v$ & Integer pairs & Point $v$ & Integer pairs\\
\hline
0 & $(0,0)^{\times4}$ & 13 & $(-1,-2)^{\times2}$\\
1 & $(0,0)^{\times4}$ & 15 & $(0,1)^{\times2}$\\
4 & $(0,0)^{\times4}$ & 16 & $(0,0)^{\times2}$\\
5 & $(0,0)^{\times2}$ & 17 & $(-1,-3)^{\times2}$\\
7 & $(0,0)^{\times2}$ & 18 & $(0,0)^{\times2}$\\
8 & $(0,0)^{\times2}$ & 19 & $(0,0)^{\times2}$\\
9 & $(0,0)^{\times2},(0,2)^{\times2}$ & 20 & $(-1,-1)^{\times2}$\\
11 & $(0,0)^{\times2}$ & 21 & $(-1,-4)^{\times2}$\\
12 & $(0,-1)^{\times4}$ & &
\end{tabular}
\end{ruledtabular}
\end{table}

For the weight-ten pattern, reducing the second coordinate of $P_B-E_{vB}$ modulo three gives the analogous even-multiplicity identity. This reduction is legitimate for the mother frame, and for the voltage precisely when $3\nu_2=0$. The anticommuting mother partners are provided for all nine frames. Their constant-sheet extension preserves the mother syndrome and has symplectic product one with the lifted ten-block word. In particular, the proof does not acquire a factor of the lift degree and applies to even degrees satisfying the closure condition.

\subsection{Completeness of the five-block support step}

The numbers of mother subsets examined at sizes one through five are $77$, $2926$, $73\,150$, $1\,353\,275$, and $19\,757\,815$. The counts with no degree-one mother point are $0,0,0,0,88$. Of the 88 five-block supports, 44 have two three-block intersections and fail the Pauli-label equations for every mother frame. The other 44 have only two-block intersections. Enumerating the nonzero labelings gives the four classes in Table~\ref{tab:five}. After quotienting by global $C_3$ rotation, the weight-five mother-word counts in lexicographic frame order are
\begin{equation}
44,\ 0,\ 0,\ 11,\ 0,\ 22,\ 11,\ 22,\ 0.
\end{equation}
An independent $2+3$ syndrome meet-in-the-middle enumeration gives the same words. Together with the projection argument in the main text, these counts establish completeness for lifted weight-five words in the integer-character family.

\subsection{The weight-sixteen witness}

Table~\ref{tab:witness} gives the actual weight-16 word for the direction in Eq.~\eqref{eq:E6}. Its support is the set of pairs $(B,u)$ shown, with the stated Pauli on each pair and identity elsewhere. Direct multiplication by the binary check matrix gives zero syndrome. Binary elimination against the stabilizer rows gives a nonzero remainder, certifying that the word is logical.

\begin{table}[tbp]
\caption{Physical weight-16 logical witness for the degree-23 code. $B$ is the zero-based mother-block label from Appendix~\ref{app:mother}, and $u\in\Z_{23}$ is the sheet.}
\label{tab:witness}
\begin{ruledtabular}
\begin{tabular}{rrc@{\qquad}rrc}
$B$ & $u$ & Pauli & $B$ & $u$ & Pauli\\
\hline
8 & 5 & $X$ & 53 & 6 & $X$\\
9 & 5 & $X$ & 58 & 6 & $Z$\\
36 & 13 & $X$ & 59 & 6 & $Z$\\
38 & 6 & $Z$ & 61 & 6 & $X$\\
39 & 6 & $Z$ & 62 & 6 & $X$\\
42 & 3 & $Z$ & 67 & 6 & $Z$\\
47 & 13 & $X$ & 70 & 5 & $Z$\\
52 & 6 & $X$ & 71 & 6 & $Z$
\end{tabular}
\end{ruledtabular}
\end{table}

\begin{samepage}
\section{Integral relations and the degree-23 basis}
\label{app:smith}

The square-boundary relation matrix has 231 rows and 210 columns after the spanning tree is contracted. A sequence of 205 integer unit-pivot eliminations leaves the nonzero residual matrix
\begin{equation}
M=\begin{pmatrix}
15&-16&-15&20&5\\
31&-30&-31&26&-5\\
-6&11&6&-8&-2\\
17&-12&-17&15&-2
\end{pmatrix}.
\label{eq:residual}
\end{equation}
\end{samepage}
The greatest common divisors of its minors of orders one through four are $1,23,529,0$. Its nonzero Smith factors are therefore $1,23,23$. Including the eliminated pivots gives 206 unit factors and two factors 23, with two free generators, proving Eq.~\eqref{eq:homology}.

The integer-character basis is primitive: its entries include a $2\times2$ minor of determinant $\pm1$, and its two vectors satisfy every square relation. At degree 23 the rank drops by two. The four saved voltage-basis vectors have independent free coordinates on incidence edges $302,303,304,307$ and satisfy all original relations. Expressing the two integer vectors in this basis yields Eq.~\eqref{eq:freebasis}; solving for their span gives Eq.~\eqref{eq:freeplane}.

For a fixed translated support and a fixed pairing, integrating the four basis voltages on a spanning forest produces a cycle-response matrix with four columns over $\F_{23}$. The same procedure on the mother-frame basis gives two columns over $\F_3$. Row reduction yields the two constraint classes in Table~\ref{tab:pairings}. Across all nine frames, exactly 24 projective voltage directions survive, all inside the free plane; 12,696 directions exclude every one of the 22 supports. These statements are rechecked from newly reconstructed pairing graphs in the independent structural audit.

\section{Additional finite-family controls}
\label{app:controls}

\subsection{Mother structures and frame response}

Table~\ref{tab:mothers} lists the local parameters of the nine constructed mothers. The incidence and pairing rules, together with the frame equations, determine a concrete family at each listed point. Figure~\ref{fig:framecontrol} compares two exhaustive mother-frame scans. PFL77 has four distance-eight and five distance-five assignments. The 24-qubit mother has a five-dimensional tree-gauge frame space, and all $3^5=243$ frames have exact distance four. All 243 frames also retain distance four under each of its two fixed degree-three and degree-five voltage choices. The different responses show why the effect of a frame change must be analyzed through the particular mother support and its cancellations.

\begin{table}[tbp]
\caption{Nine constructed PFL mother structures. $v=|V|$, $b$ is block size, and $h_3$ is the tree-gauge mother-frame dimension. $R_{\rm des}$ is the design rate.}
\label{tab:mothers}
\begin{ruledtabular}
\begin{tabular}{rrrrrrr}
$v$ & $b$ & $|\cB|$ & $w$ & $J$ & $R_{\rm des}$ & $h_3$\\
\hline
9 & 3 & 18 & 6 & 6 & $0$ & 2\\
9 & 3 & 24 & 8 & 6 & $1/4$ & 5\\
6 & 3 & 20 & 10 & 6 & $2/5$ & 9\\
16 & 4 & 40 & 10 & 8 & $1/5$ & 9\\
13 & 3 & 52 & 12 & 6 & $1/2$ & 15\\
19 & 4 & 57 & 12 & 8 & $1/3$ & 1\\
25 & 5 & 60 & 12 & 10 & $1/6$ & 0\\
15 & 3 & 70 & 14 & 6 & $4/7$ & 21\\
22 & 4 & 77 & 14 & 8 & $3/7$ & 2
\end{tabular}
\end{ruledtabular}
\end{table}

\subsection{The PFL-19 cyclic plateau and affine controls}

The 57-qubit PFL-19 mother provides a second finite-family comparison at $w=12$ and $J=8$. For its fixed integer-character cyclic subfamily, all lift degrees $\ell=1,\ldots,52$ have exact distance eight, as shown in Fig.~\ref{fig:pfl19}. In this catalogue the block lengths range from 57 to 2964 and the logical-qubit counts are $k=19\ell+2\mathbf{1}_{3\mid\ell}$. The increasing code size therefore increases capacity while the shortest logical remains at weight eight throughout the measured range.

The affine representatives use sheet permutations of the form $x\mapsto s^{\phi_e}x+b_e$ over a finite field. Among the 13 saved representatives, 627-qubit codes have certified distance at least 11, and 1539-qubit codes have certified distance at least 13. Figure~\ref{fig:pfl19}(b) gives every interval, keeping its complete lower-bound certificate and physical upper witness distinct. This control illustrates the same design question in a different mother structure: changing how paths act on the sheets can remove short logicals that persist as a particular cyclic subfamily grows.

\clearpage
\onecolumngrid
\noindent\begin{minipage}[b]{\textwidth}
\centering
\includegraphics[width=\textwidth]{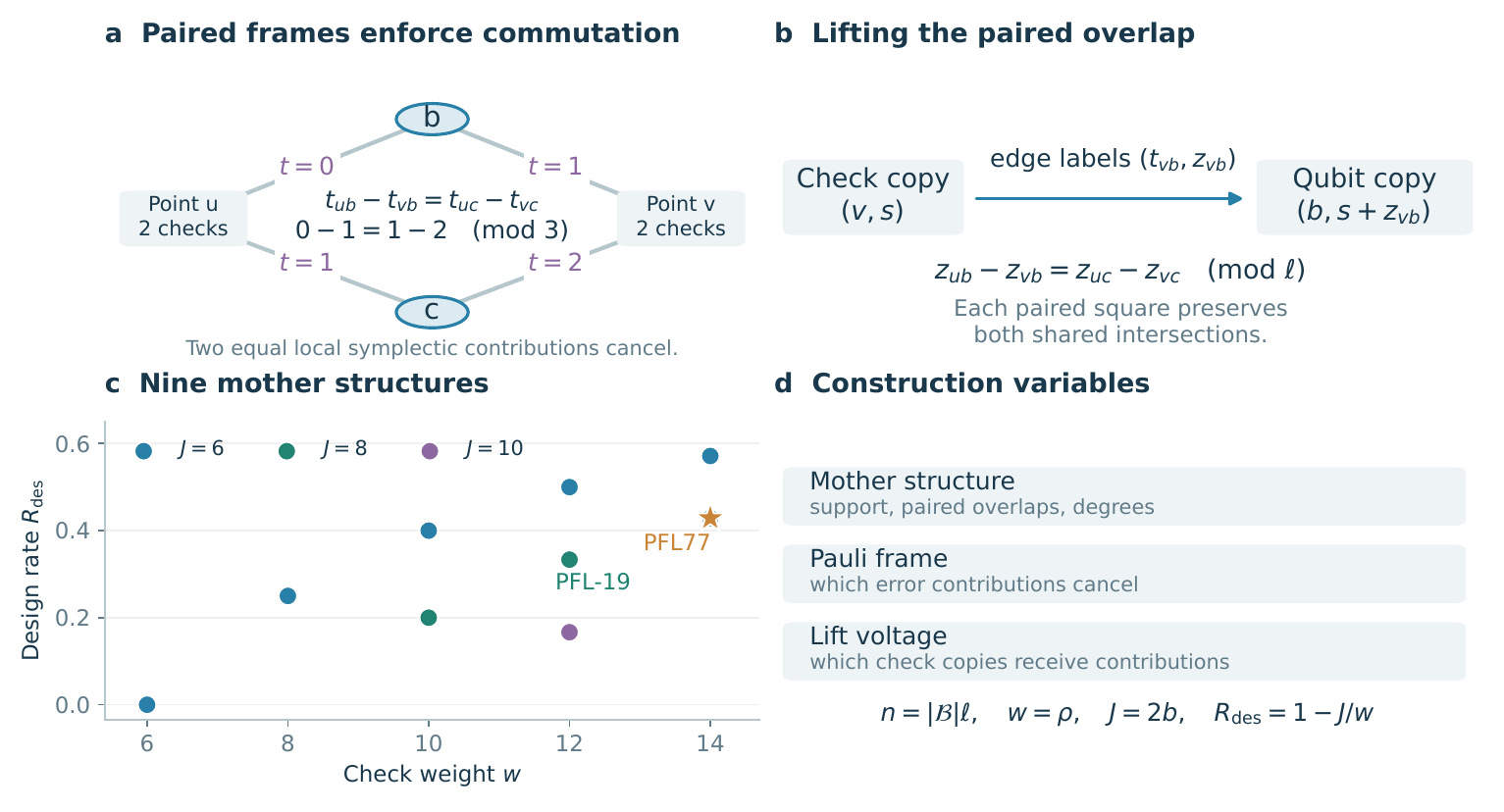}
\captionof{figure}{Paired-frame construction and local resources. (a) Equal frame differences make the local symplectic contributions cancel. (b) Flat voltages preserve paired intersections. (c) Check weight, participation, and design rate of nine mother structures; the star marks PFL77. (d) Mother support, Pauli frames, and voltages control distinct parts of the construction. Rates follow Eq.~\eqref{eq:resources}.}
\label{fig:architecture}
\end{minipage}\par
\vspace{10pt}
\noindent\begin{minipage}[b]{\textwidth}
\centering
\includegraphics[width=\textwidth]{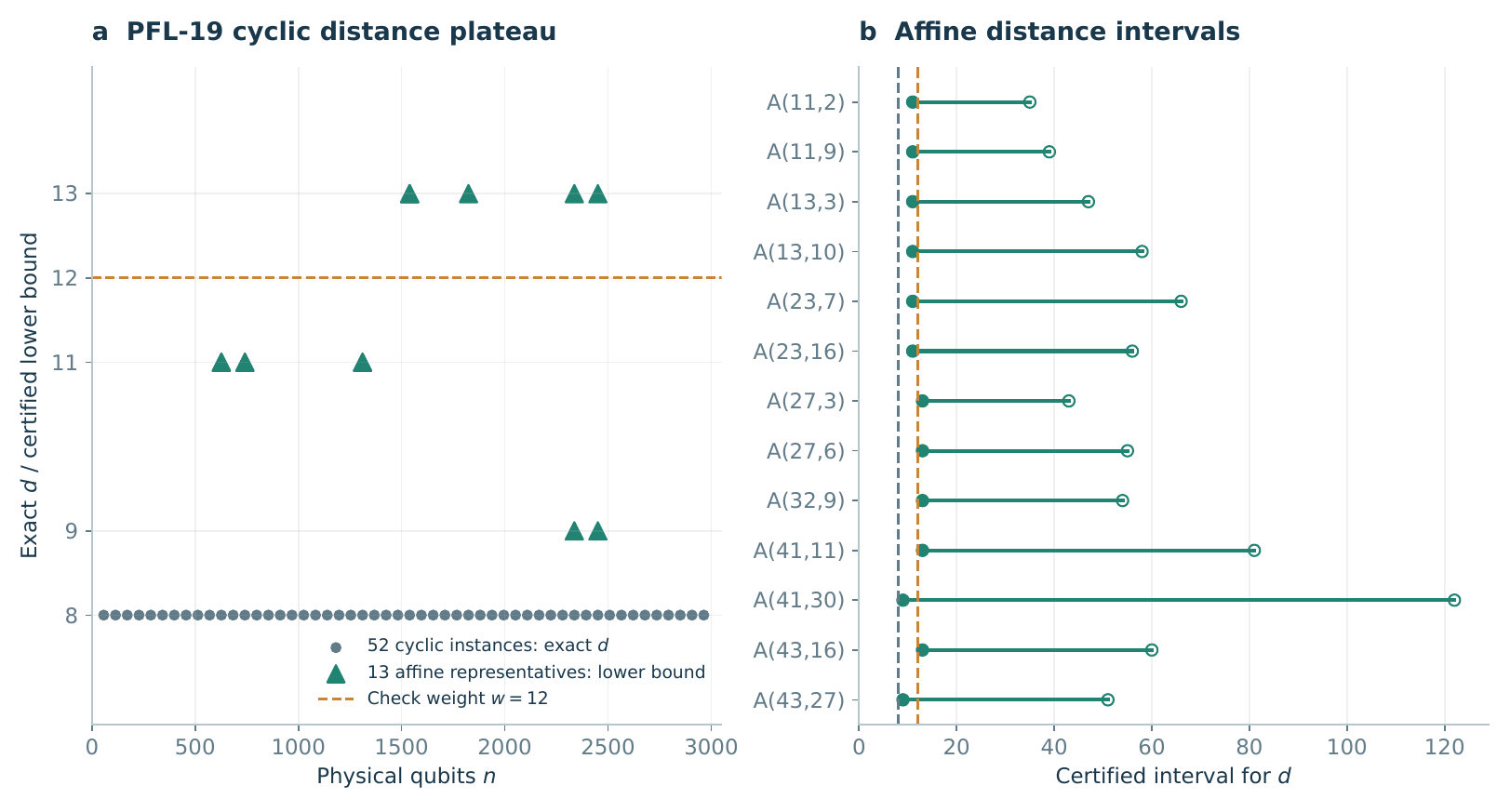}
\captionof{figure}{Additional lift comparison for PFL-19, with $w=12$ and $J=8$. (a) Exact distances of 52 cyclic lifts and certified lower bounds of 13 affine representatives; coincident points overlap. The horizontal line marks check weight 12. (b) Complete affine distance intervals, with filled lower and open upper endpoints. The cyclic plateau covers degrees one through 52.}
\label{fig:pfl19}
\end{minipage}\par
\newpage
\noindent\begin{minipage}[b]{\textwidth}
\centering
\includegraphics[width=\textwidth]{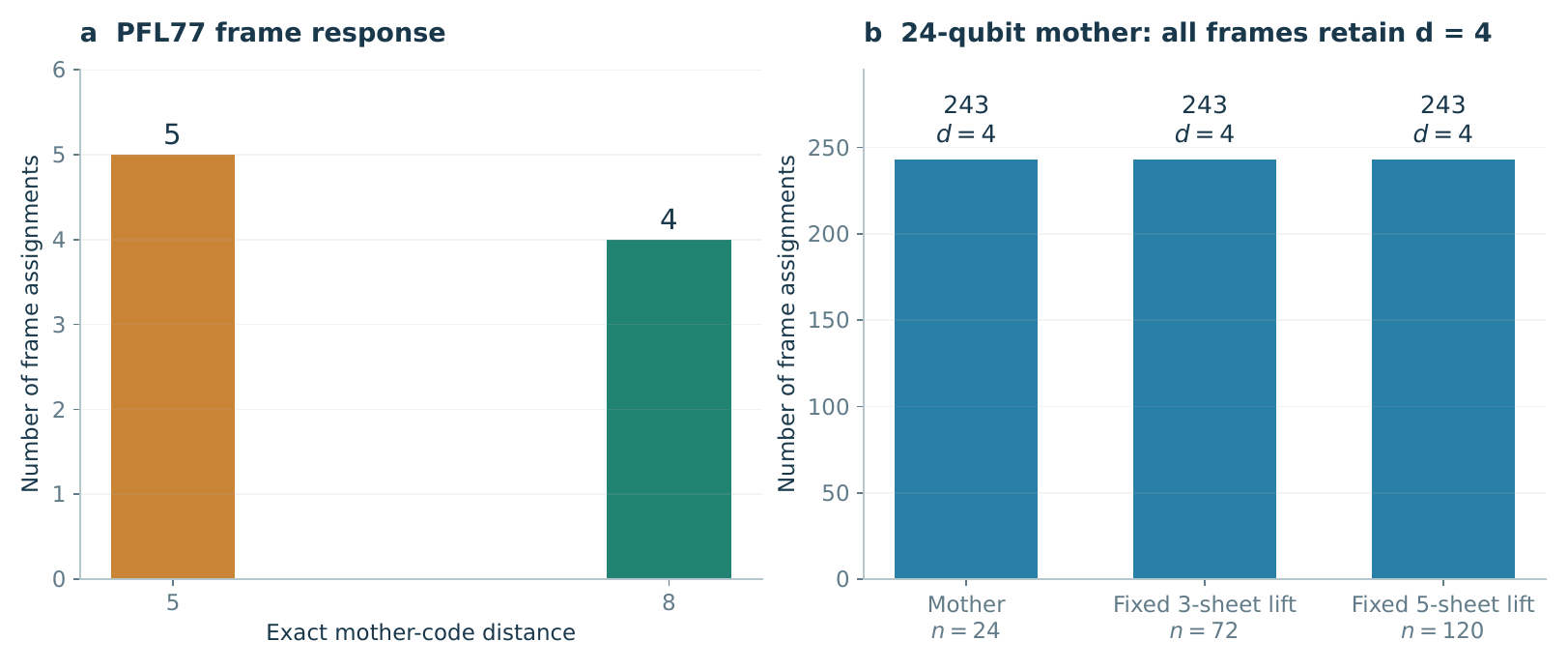}
\captionof{figure}{Exhaustive frame controls on two mother structures. (a) The distance distribution across the nine PFL77 mother frames. (b) All 243 frames of the 24-qubit mother, together with each of its two fixed cyclic-voltage lifts. Every entry in each of the three groups has exact distance four. Counts refer to frame assignments.}
\label{fig:framecontrol}
\end{minipage}\par
\twocolumngrid
\bibliography{references}
\end{document}